\documentclass{ifacconf}
\usepackage{graphicx,natbib,amsmath}
\usepackage{booktabs}
\usepackage{tabularx}
\usepackage{amssymb}
\usepackage{color}
\usepackage{float}
\usepackage{placeins}

\usepackage{titlesec}
\titlespacing*{\section}{0pt}{6pt}{3pt}
\titlespacing*{\subsection}{0pt}{4pt}{2pt}

\FloatBarrier

\newcommand{\GBP}{\textsterling}
\begin{document}
\begin{frontmatter}

\title{LLM-based Multi-Agent Coordination for Supply Chain Disruption Recovery under Partial Information}

\author[First]{Ge Zheng}
\author[First]{Guangya Hao}
\author[First]{Lea Karbevska}
\author[First,Second]{Alexandra Brintrup}

\address[First]{University of Cambridge, Cambridge, United Kingdom.}
\address[Second]{The Alan Turing Institute, London, United Kingdom.}
\address{E-mail: \{gz305, ab702\}@cam.ac.uk.}

\begin{abstract}

Supply chain disruption recovery requires timely coordination among firms with partial information. 
We investigate large language model (LLM)-based coordination in simulated production recovery involving a buyer, supplier, and carrier. 
We evaluate three LLM-based multi-agent settings (baseline, decision aids, and decision aids with guardrails) against a rule-based benchmark using 192 disruption cases. 
Baseline LLM agents incur higher operating costs than the benchmark. 
The setting with decision aids reduces cost-inefficient recoveries but increases missed recovery opportunities. 
Guardrails reduce costs relative to decision aids alone, but identifying the least-cost recovery package remains challenging. 
This highlights the importance of information acquisition and action constraints.


\end{abstract}
\end{frontmatter}

\section{Introduction}

Supply chain disruptions are often unpredictable, requiring participating firms to make timely decisions to minimise their operational and economic impacts \citep{brintrup2024digital}. 
At the operational level, disruptions such as delayed or missed deliveries of critical components can compromise production schedules \citep{kong2024federated}.
Manufacturers must therefore evaluate alternative recovery strategies, such as arranging a replacement delivery or switching to alternative production jobs.

Following a supplier or carrier disruption, production recovery requires the coordination of material supply, transport arrangements, and production schedules. 
The feasibility and cost of recovery depend on the compatibility of operational resources distributed across participating firms. 
However, each firm has access to only partial operational information, making it difficult to identify feasible and cost-effective recovery alternatives without coordination with other supply chain partners.

Inter-firm coordination under partial information has long been recognised as a challenge in supply chain management. 
\citet{stadtler} develop a collaborative planning framework to examine how independent firms coordinate their operations under information asymmetry and potentially conflicting objectives. 
Multi-agent systems provide an approach to addressing this challenge by enabling autonomous agents to exchange information and coordinate local decisions \citep{xu2021will}. 
In the context of disruption recovery, \citet{tan2020} propose a multi-agent scheduling mechanism that combines local optimisation and negotiation to adapt production plans following supply chain disruptions. 
Similarly, \citet{bi} develop a distributed decision-making approach for disruption response and investigate the trade-offs between recovery performance, computational requirements, and network communication. 
These studies demonstrate the potential of multi-agent systems for coordinating disruption recovery without relying entirely on centralised decision-making.

Recent advances in large language models (LLMs) have introduced new approaches for multi-agent coordination. 
\citet{liu2024autonomous} investigate collaborative task completion under information asymmetry and develop an LLM-based multi-agent system in which agents proactively exchange information required to complete a shared task. 
In supply chain management, \citet{jannelli} develop LLM-based consensus-seeking frameworks for inventory coordination, demonstrating their potential to reduce the bullwhip effect. 
\citet{liang} investigate LLM-based contract negotiation under asymmetric demand information, highlighting the challenges of achieving economically favourable agreements. 
More recently, LLM-based agents have also been applied to supply chain disruption management. 
\citet{almahri2026} integrate specialised agents and knowledge graphs to identify disruption exposure and support alternative sourcing, while \citet{alhumdan2026} combine LLMs, multi-agent systems, and digital twins to support coordinated disruption response in multimodal logistics.

While these studies demonstrate the potential of LLM-based agents for supply chain decision-making, their ability to coordinate interdependent operational recovery decisions, when relevant information is distributed across supply chain partners, remains unexplored. 
In this context, identifying a feasible recovery package requires not only assessing available alternatives but also determining which partner to consult and when sufficient information has been acquired to make a recovery decision. 
Under communication constraints, agents must balance further information acquisition against the need to secure commitments from participating firms. 
It remains unclear how effectively LLM-based agents manage this trade-off and whether additional decision information and action constraints improve their coordination performance.

These observations motivate our research question: \textit{How do LLM-based agents coordinate operational decisions when each participating firm has only partial information?} 
We investigate this question through a simulated case of production recovery following a supplier or carrier disruption. 
We develop an LLM-based multi-agent system in which the buyer coordinates with the supplier and carrier to determine whether to recover the affected production job or switch to an alternative job. 
We then evaluate the proposed system and the effects of decision aids and guardrails on incremental operating cost and recovery decision quality against a rule-based multi-agent system.

The remainder of this paper is organised as follows. 
Section~\ref{sec:operation model} describes the proposed LLM-based multi-agent system, and Section~\ref{sec:experimental design} presents the experimental design. 
Section~\ref{sec:results} explains the experimental results, a discussion of the findings and research limitations while Section~\ref{sec:conclusion} concludes the paper.

\section{Operational Model}
\label{sec:operation model}

\subsection{Problem Definition}

We consider a production job comprising two stages, each requiring a material delivery. 
The first delivery is fixed. 
At time zero, either the carrier cancels the scheduled second pickup or the supplier loses the reserved inventory, resulting in the cancellation of the associated pickup. 
All decision-making approaches start with the same production and delivery plan and receive the same disruption notification.

Let $q$ denote the material demand for the second production stage, $d$ the delivery deadline, and $m$ the permitted deferral. 
The buyer makes the binary production scheduling decision $z\in\{0,1\}$ that determines the adjusted deadline $d+zm$ and rescheduling cost $zh$. 
A supplier release $s$ is characterised by its dispatch site $a_s$, material availability time $r_s$, available quantity $u_s$, and handling cost $h_s$. 
A carrier slot $v$ is characterised by its pickup site $a_v$, pickup time $p_v$, transit time $\tau_v$, transport capacity $u_v$, and transportation cost $k_v$. 
A recovery package $(s, v, z)$ is feasible if:
\begin{align}
a_s &= a_v, & q &\leq \min(u_s,u_v), \nonumber\\
r_s &\leq p_v, & p_v+\tau_v &\leq d+zm.
\label{eq:feasible}
\end{align}
The buyer either recovers the affected production job by confirming a feasible recovery package at cost $(h_s+k_v+zh)$ or switches to an alternative production job at cost $F$.
All costs represent incremental operating costs in pounds sterling, excluding model inference costs.

Let $\mathcal{P}$ denote the set of all recovery packages satisfying Eq.~(\ref{eq:feasible}). 
An independent full-information evaluator determines the minimum achievable cost: 
\begin{equation} \label{eq:optimal}
C^\star=\min\!\left\{F, \min_{(s,v,z)\in\mathcal{P}}(h_s+k_v+zh)\right\}.
\end{equation}
If $\mathcal{P}=\emptyset$, the inner minimum is defined as $+\infty$. 
The realised cost is the cost of the confirmed recovery package, or $F$ if the buyer switches jobs or exhausts the communication budget without confirming a feasible package.
The evaluator's information is not accessible to the agents. 

\subsection{Information and Coordination Protocol}

\begin{figure}[H]
    \centering
    \includegraphics[width=1.0\linewidth]{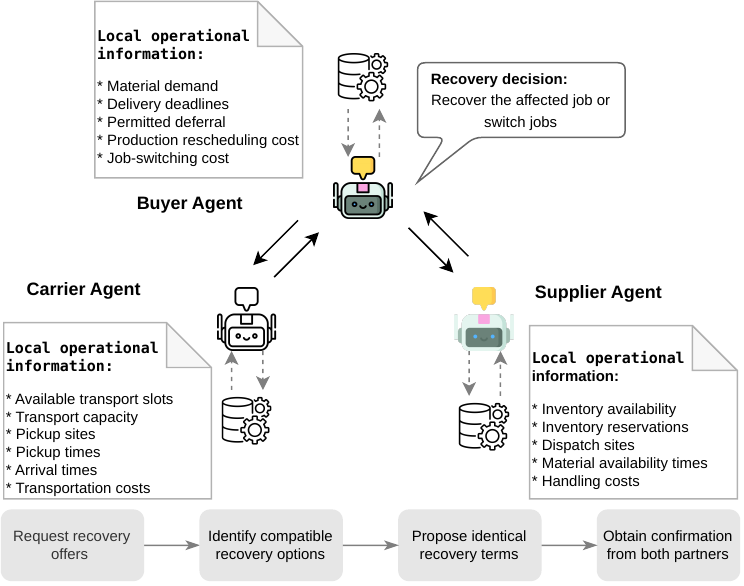}
    \caption{LLM-based multi-agent coordination for supply chain disruption recovery under partial information.}
    \label{fig:multiagent syetem.}
\end{figure}

As illustrated in Fig.~\ref{fig:multiagent syetem.}, the proposed LLM-based multi-agent system adopts a buyer-led coordination architecture in which the buyer communicates separately with the supplier and carrier.
Each agent has access to its local operational records including the initial delivery plan, the disruption notification, and messages addressed to it.
No agent has direct access to the operational records of another agent.

The buyer requests recovery offers from either partner, specifying the required material quantity and latest acceptable delivery time. 
Each partner responds by disclosing an additional offer or indicating that no further offers will be provided. 
A deterministic feasibility and cost assessment module identifies feasible recovery packages according to Eq.~(\ref{eq:feasible}) and calculates their costs using only disclosed offers.  
Based on this information, the buyer decides whether to request additional offers, propose a recovery package, or switch to an alternative production job.

Implementing a recovery package requires confirmation from both partners, involving four messages: one proposal and one confirmation for each partner. 
Both partners must confirm the same package, and any modification that invalidates previous confirmations requires renewed agreement. 
Once confirmed, a deterministic commitment validation module verifies the confirmed package against the current operational records and Eq.~(\ref{eq:feasible}). 
Notes that neither module determines the buyer's recovery decision. 

The coordination process operates under a shared communication budget of $B$ messages, with each transmitted message or invalid action consuming one unit. 
All agents observe the remaining communication budget. 
Message exchanges incur no operating cost and do not advance simulated operational time. 
If the communication budget is exhausted without a validated recovery package, the buyer switches to an alternative production job.

\section{Experimental Design}
\label{sec:experimental design}

\subsection{Scenarios and Data}
Due to the lack of operational datasets containing both disclosed and undisclosed recovery offers, we generate synthetic disruption cases to enable controlled comparisons between decision-making approaches and determine the minimum achievable recovery cost.

A seeded data generator is used to construct operational templates comprising the buyer's production schedule and material demand, the initial delivery plan, supplier inventory resources, carrier transport resources, and associated costs. 
Material demand ranges from 12 to 30 units. 
The second production stage is scheduled 45--75 minutes after the first, with a permitted deferral of 10--30 minutes. 
Each template includes one or two supplier sites and two to five replacement transport slots. 
Production rescheduling and transportation costs range from \GBP20--\GBP100 and \GBP60--\GBP240, respectively. 
These parameter ranges define the simulated operational setting and are not calibrated against industrial data.

For each disruption source, we consider three recovery scenarios:
\begin{itemize}
    \item \textit{Direct}: at least one feasible recovery package satisfies the original delivery deadline.

    \item \textit{Coupled}: a feasible recovery package exists only if the second production stage is deferred.

    \item \textit{No feasible recovery}: no recovery package satisfies the operational constraints, even with the permitted deferral.
\end{itemize}

We classify these scenarios by considering operational feasibility rather than cost. 
Switching to an alternative production job may therefore remain the least-cost decision in direct and coupled scenarios.

We generate 32 operational templates, each producing six disruption cases corresponding to two disruption sources and three recovery scenarios, yielding 192 cases. 
Within each template, supplier and carrier disruption cases share the same buyer, initial delivery plan, supplier sites, and carrier resource records. 
Based on preliminary experiments with different communication budgets, we set $B=16$ messages 
for the main experiments.

\subsection{Benchmarks}

Two benchmarks are considered: a rule-based multi-agent system operating under the same information and communication constraints, and a full-information evaluator.

The rule-based multi-agent system follows the common coordination protocol but selects actions according to predefined rules. 
The buyer prioritises requesting offers from the partner consulted less frequently and considers only recovery packages costing less than $F$ for confirmation. 
The buyer seeks confirmation of the least-cost affordable package, if available, when (i) at least one partner has confirmed a package, (ii) fewer than seven messages remain, or (iii) both partners have indicated that no further offers are available. 
Otherwise, the buyer continues requesting offers while an affordable recovery package can still be secured within the remaining communication budget. 
The supplier discloses its lowest-cost available material release, while the carrier discloses its lowest-cost available transport slot satisfying the requested delivery deadline. 
Both partners confirm admissible recovery packages that incorporate their respective offers.

The full-information evaluator determines the minimum 
achievable recovery cost $C^\star$ according to Eq.~\eqref{eq:optimal} and verifies the recovery scenario classification. 
It operates independently of the agents and provides a theoretical lower bound on operating cost for evaluating recovery decision quality.

\subsection{Multi-agent System Settings}

All three agents use Qwen3-30B-A3B-Instruct-2507, deployed locally through LM Studio with 4-bit MLX quantisation and separate agent contexts. 
At each decision step, the agent receives a fixed format of the system prompt including local operational records, messages addressed to it, the remaining communication budget, and an indexed list of admissible actions. 
The agent returns an action index with a temperature of 0.2, an eight-token output limit, and reasoning mode disabled. 
Index-based action selection ensures consistency in message construction, feasibility assessment, and cost calculation across systems. 
A low temperature is used to reduce variability in action selection, while reasoning mode is disabled to limit inference overhead. 
The eight-token output limit is sufficient for action selection, as all model responses contain only two tokens and none are truncated.

To investigate the effects of decision support and action constraints on LLM-based coordination, we consider three settings, as summarised in Table~\ref{tab:agent_settings}.

\begin{table}[H]
\centering
\caption{Comparison of the three LLM-based multi-agent 
system settings.}
\label{tab:agent_settings}
\small
\setlength{\tabcolsep}{3pt}
\begin{tabularx}{\columnwidth}{Xccc}
\toprule
System component & Baseline & 
\shortstack{Decision\\aids} & 
\shortstack{Aids and\\guardrails} \\
\midrule
Additional decision information 
    & -- & \checkmark & \checkmark \\
Additional action constraints 
    & -- & -- & \checkmark \\
Automatic execution of a single admissible action 
    & -- & \checkmark & \checkmark \\
\bottomrule
\end{tabularx}
\end{table}

\textit{Baseline LLM agents:} Agents select actions according to the common coordination protocol without additional decision aids or guardrails.

\textit{LLM agents with decision aids:} The buyer receives additional information on (i) the cost difference between each feasible recovery package and the job-switching cost $F$, (ii) the number of messages required to confirm each package, and (iii) the remaining communication budget after an additional request and response. 
The information available to the supplier and carrier remains unchanged.

\textit{LLM agents with decision aids and guardrails:} In addition to decision aids, four constraints are imposed on action selection:
\begin{enumerate}
    \item[1)] The buyer can only propose recovery packages 
    costing less than $F$.

    \item[2)] An additional offer request is permitted only if sufficient messages remain after the response to confirm the affordable recovery package requiring the fewest additional messages. 
    If no affordable package has been identified, at least four messages must remain.

    \item[3)] The buyer can switch jobs only when neither an affordable recovery package nor an admissible offer request remains.

    \item[4)] The supplier and carrier must confirm admissible recovery packages incorporating their respective disclosed offers.
\end{enumerate}

In both settings with decision aids, a single admissible action is executed automatically without invoking the LLM. 
All three settings share the same coordination protocol, feasibility and cost assessment module, and commitment validation module.

\subsection{Experimental Evaluation}

The rule-based multi-agent system and the three LLM-based settings are evaluated on the same 192 disruption cases under identical operational conditions. 
The rule-based system is evaluated once per case, while each LLM-based setting is evaluated three times using different random seeds such as 173, 419, and 811 to account for variability in LLM-based action selection. 
This yields a total of 1,920 experimental runs. 
For each run, we record the final recovery decision, incremental operating cost, number of messages exchanged, and partner confirmations. 
The sequence of agent actions is replayed in a separate simulation instance to verify the recorded outcomes.

The primary evaluation metric is the mean incremental operating cost following a disruption. 
For each combination of disruption source and feasible recovery scenario (direct or coupled), the results of the three LLM runs are averaged within each case.
Three paired cost differences are then calculated for each operational template:
\begin{enumerate}
    \item Baseline LLM agents minus the rule-based 
    multi-agent system.
    \item LLM agents with decision aids minus baseline 
    LLM agents.
    \item LLM agents with decision aids and guardrails 
    minus LLM agents with decision aids.
\end{enumerate}
A negative cost difference indicates a lower operating cost for the first setting in each comparison. 
Percentile-based 95\% confidence intervals are estimated using 10,000 bootstrap resamples of the 32 operational templates, preserving the dependence between cases generated from the same template. 
A cost difference is considered statistically distinguishable from zero when its confidence interval excludes zero. 
The confidence intervals are not adjusted for multiple comparisons.

Recovery decision quality is assessed against the minimum achievable operating cost determined by the full-information evaluator.
Three categories of suboptimal recovery decisions are considered:

\begin{itemize}
    \item \textit{Cost-inefficient recovery}: the buyer confirms a feasible recovery package with a cost greater than the job-switching cost $F$.

    \item \textit{Missed recovery opportunity}: the buyer switches to an alternative production job when a feasible recovery package costing less than $F$ exists.

    \item \textit{Suboptimal package selection}: the buyer confirms a recovery package whose cost does not exceed $F$ but is greater than the minimum feasible recovery package cost.
\end{itemize}

The first two categories assess whether the buyer correctly decides between production recovery and job switching, while the third assesses the quality of recovery package selection.

\section{Results and Discussion}
\label{sec:results}

\subsection{Recovery Cost}

Table~\ref{tab:recovery_cost} presents the mean incremental operating costs and paired cost differences for the four multi-agent systems under carrier and supplier disruptions. 
The rule-based multi-agent system achieves the lowest mean operating cost across both disruption sources and feasible recovery scenarios.

\begin{table*}[!t]
\centering
\footnotesize
\setlength{\tabcolsep}{4pt}
\caption{Mean incremental operating costs and paired cost differences under a communication budget of 16 messages. 
All costs are expressed in \GBP. 
Values in brackets indicate 95\% template-bootstrap confidence intervals. 
Negative cost differences indicate lower operating costs relative to the corresponding comparator.}
\label{tab:recovery_cost}
\begin{tabular}{llrrll}
\toprule
Disruption & Multi-agent system & 
\multicolumn{2}{c}{Mean operating cost} &
\multicolumn{2}{c}{Paired cost difference} \\
\cmidrule(lr){3-4}\cmidrule(lr){5-6}
source & & Direct & Coupled & Direct & Coupled \\
\midrule

Carrier 
& Rule-based & 123.4 & 176.1 & -- & -- \\
& Baseline LLM & 141.8 & 203.1 
& +18.4 [8.3, 29.4] & +27.0 [11.9, 45.0] \\
& LLM + aids & 163.4 & 205.8 
& +21.6 [5.6, 39.9] & +2.8 [$-$17.3, 19.5] \\
& LLM + aids + guardrails & 135.4 & 183.8 
& $-$28.0 [$-$46.9, $-$12.7] 
& $-$22.0 [$-$35.9, $-$9.7] \\

\midrule

Supplier 
& Rule-based & 148.0 & 190.9 & -- & -- \\
& Baseline LLM & 165.2 & 210.8 
& +17.2 [4.6, 31.5] & +19.9 [6.7, 37.1] \\
& LLM + aids & 183.0 & 227.5 
& +17.8 [5.2, 32.9] & +16.7 [$-$6.2, 38.5] \\
& LLM + aids + guardrails & 152.4 & 195.9 
& $-$30.6 [$-$50.1, $-$13.5] 
& $-$31.6 [$-$52.7, $-$13.8] \\

\bottomrule
\end{tabular}

\vspace{2pt}
\parbox{\textwidth}{\footnotesize
\textit{Note:} Paired comparisons are baseline LLM \textit{versus} rule-based, (LLM+aids) \textit{versus} baseline LLM, and 
(LLM+aids+guardrails) \textit{versus} (LLM+aids).}
\end{table*}

Compared with the rule-based system, baseline LLM agents incur additional operating costs ranging from \GBP17.2 to \GBP27.0, with all four confidence intervals excluding zero. 
The setting with decision aids increases mean operating costs by \GBP21.6 and \GBP17.8 in direct recovery scenarios following carrier and supplier disruptions, respectively. 
The corresponding cost differences in coupled recovery scenarios are inconclusive, as both confidence intervals include zero.

Introducing guardrails reduces mean operating costs by \GBP22.0--\GBP31.6 relative to the setting with decision aids alone, with all four confidence intervals excluding zero. 
These results demonstrate the effectiveness of guardrails in improving recovery performance under the common coordination protocol.

Despite these improvements, LLM agents with decision aids and guardrails incur higher operating costs than the rule-based system following carrier disruptions, with mean cost differences of \GBP12.0 (95\% CI: [3.2, 22.6]) and \GBP7.7 (95\% CI: [1.2, 15.9]) in direct and coupled recovery scenarios, respectively. 
Following supplier disruptions, the corresponding differences are \GBP4.4 (95\% CI: [$-$2.1, 12.6]) and \GBP5.0 (95\% CI: [0.0, 12.8]), with neither confidence interval excluding zero.
In cases without feasible recovery packages, all four multi-agent systems switch to alternative production jobs and therefore incur identical incremental operating costs.

\subsection{Recovery Decision Quality}

Table~\ref{tab:decision_quality} presents the three categories of suboptimal recovery decisions for each multi-agent system. 
The rule-based multi-agent system achieves the minimum operating cost in 127 of the 128 cases. 
In the remaining case, the system selects a recovery package that is less costly than job switching but more costly than another feasible package.

\begin{table*}[!t]
\centering
\footnotesize
\setlength{\tabcolsep}{5pt}
\caption{Suboptimal recovery decisions in cases with feasible recovery packages under a communication budget of 16 messages. 
Values represent the number of suboptimal decisions relative to the number of experimental runs for each multi-agent system and disruption source.}
\label{tab:decision_quality}
\begin{tabular}{llccc}
\toprule
Disruption & Multi-agent system &
Cost-inefficient & Missed recovery & Suboptimal package \\
source & & recovery & opportunity & selection \\
\midrule

Carrier
& Rule-based & 0/64 & 0/64 & 0/64 \\
& Baseline LLM & 23/192 & 8/192 & 33/192 \\
& LLM + aids & 15/192 & 39/192 & 16/192 \\
& LLM + aids + guardrails & 0/192 & 0/192 & 29/192 \\

\midrule

Supplier
& Rule-based & 0/64 & 0/64 & 1/64 \\
& Baseline LLM & 18/192 & 13/192 & 16/192 \\
& LLM + aids & 5/192 & 45/192 & 13/192 \\
& LLM + aids + guardrails & 0/192 & 0/192 & 23/192 \\

\bottomrule
\end{tabular}
\end{table*}

For the baseline LLM agents, suboptimal package selection and cost-inefficient recovery occur more frequently than missed recovery opportunities. 
Compared with the baseline setting, the setting with decision aids reduces these two types of errors but increases missed recovery opportunities from 21 (=8+13) to 84 (=39+45) across both disruption sources. 
Of these 84 missed recovery opportunities, 76 result from job-switching decisions made within the first seven messages, while only five occur after the communication budget is exhausted. 
This indicates that the buyer frequently terminates the coordination process before identifying less costly recovery alternatives.

Introducing guardrails eliminates both cost-inefficient recoveries and missed recovery opportunities under the 16-message communication budget. 
The absence of cost-inefficient recoveries follows directly from the cost constraint on recovery proposals, whereas the absence of missed recovery opportunities is an observed experimental outcome. 
However, the number of suboptimal package selections increases from 29 (=13+16) to 52 (=29+23) across both disruption sources relative to the setting with decision aids alone. 
Despite this increase, the total number of suboptimal recovery decisions decreases 
from 133 (=20+84+29) to 52.

Analysis of the 52 suboptimal package selections in the setting with decision aids and guardrails reveals that, in 51 instances, the buyer proposes the least-cost recovery package among the disclosed offers before a cheaper alternative is disclosed. 
This suggests that the remaining challenge lies primarily in the acquisition of operational information rather than the assessment of available recovery packages. 
Although guardrails improve the decision between production recovery and job switching, identifying the least-cost recovery package remains a separate challenge.

\subsection{Discussion and Limitations}

The results highlight two challenges in LLM-based coordination under partial information: acquiring relevant operational information and determining when sufficient information has been obtained to make a recovery decision. 
Under the structured coordination protocol, the performance of the rule-based multi-agent system demonstrates the effectiveness of predefined decision rules for the operational problem considered. 
Providing additional decision information may have limited benefits for coordination performance, as agents may still terminate information acquisition prematurely. 
Although guardrails prevent economically unfavourable recovery proposals and restrict premature job-switching decisions, their effectiveness in identifying the least-cost recovery package remains limited by the information acquired from supply chain partners.

These findings complement existing research on LLM-based supply chain decision-making. \citet{liang} demonstrate that LLM agents can accept economically unfavourable agreements, while \citet{dhar} show that local decisions by collaborating agents can adversely affect system-level performance. 
Our findings further highlight the importance of information acquisition and termination decisions in coordinating supply chain disruption recovery under partial information.

This study also leaves several limitations unsolved. 
First, the simulated operational data are not calibrated against industrial disruption records, limiting the generalisability of the findings to real-world supply chains. 
Second, the evaluation is limited to one quantised LLM checkpoint and a fixed prompting configuration. 
Third, the communication budget and decision support mechanisms were informed by preliminary experiments using the same disruption cases. 
The results therefore do not constitute an independent out-of-sample evaluation.

\section{Conclusion and Future Work}
\label{sec:conclusion}

This study investigates how LLM-based agents coordinate operational decisions when participating firms have only partial information. 
We develop an LLM-based multi-agent system comprising a buyer, a supplier, and a carrier, and evaluate its performance through simulated production recovery following supplier and carrier disruptions.
The results show that the rule-based multi-agent system outperforms the baseline LLM agents under the structured coordination protocol. 
The setting with decision aids reduces cost-inefficient recoveries and suboptimal package selections but increases missed recovery opportunities. 
Introducing guardrails reduces incremental operating costs and eliminates both cost-inefficient recoveries and missed recovery opportunities under the 16-message communication budget. 
However, the buyer may still commit to a feasible recovery package before a less costly alternative is disclosed. 

These findings highlight that effective LLM-based coordination depends not only on assessing available recovery alternatives but also on acquiring relevant operational information and determining when to make a recovery decision.

Future research will investigate adaptive information acquisition strategies that balance the potential cost savings from additional recovery offers against communication requirements. 
Further experiments using new operational templates, different communication budgets, and multiple LLMs will assess the generalisability of the findings. 
The effects of assigning different LLMs to individual supply chain roles will also be examined to better understand their contributions to information acquisition, offer disclosure, and recovery decision-making.

\section*{Acknowledgements}
The authors acknowledge funding provided through the UK–Southeast Asia Vaccine Manufacturing Research Hub.
The Hub is funded by the Department of Health and Social Care using UK International Development funding and is managed by EPSRC. 
The views expressed in this publication are those of the author(s) and not necessarily those of the Department of Health and Social Care.

\section*{Declaration of Generative AI Use}
The authors used ChatGPT (OpenAI) for grammar checking and language editing. 
The authors reviewed and edited the AI-assisted text and take full responsibility for the content of the publication.

\bibliography{references}
\end{document}